\documentclass{ieeetj}

\usepackage[english]{babel}
\usepackage{orcidlink}
\usepackage{amsmath}
\usepackage{bm}
\usepackage{graphicx}
\usepackage{tikz}
\usepackage{pgfplots}
\usepackage{siunitx}
\pgfplotsset{compat=1.18}
\usepackage[caption=false]{subfig}
\usetikzlibrary{calc}
\usetikzlibrary{positioning}
\usepackage{nicefrac}
\def\BibTeX{{\rm B\kern-.05em{\sc i\kern-.025em b}\kern-.08em
    T\kern-.1667em\lower.7ex\hbox{E}\kern-.125emX}}
\AtBeginDocument{\definecolor{tmlcncolor}{cmyk}{0.93,0.59,0.15,0.02}\definecolor{NavyBlue}{RGB}{0,86,125}}

\def\OJlogo{}
\def\seclogo{}

\begin{document}
\receiveddate{}
\reviseddate{}
\accepteddate{}
\publisheddate{}
\currentdate{}
\doiinfo{}

\markboth{Resilient One-Class SVM and kNN Under Data Drift}{Roth and Sezgin}

\title{Resilient One-Class SVM and kNN Under Data Drift}
\author{Stefan Roth\,\orcidlink{0000-0003-4408-3306} and Aydin Sezgin\,\orcidlink{0000-0003-3511-2662}}%
\affil{Ruhr University Bochum, Institute of Digital Communication Systems, 44801 Bochum, Germany}
\corresp{Corresponding author: Stefan Roth (e-mail: stefan.roth-k21@rub.de).}%
\authornote{This work was supported by the German Federal Ministry of Research, Technology and Space (BMFTR) project IGEL-AI [grant agreement number 16KIS2342].}

\begin{abstract}
One-class classification tools can achieve anomaly detection or outlier detection that only depends on statistical knowledge of legitimate data, but not on statistical knowledge of anomalies. Support vector machines (SVMs) and $k$ nearest neighbours (kNN) are lightweight machine learning techniques that were originally designed for multi-class classification, but for which also one-class versions exist. This work proposes multiple dynamically adaptive one-class SVM and kNN methods that are resilient towards drifts in the data and only depend on a marginal set of model assumptions. A pointed one-class SVM algorithm is created by placing the hyperplane from the centre of the previous measurements in the direction of the new measurement, while having the exact position depend on the distribution of previous measurements. By computing a sphere around the previous measurements, a spherical one-class SVM algorithm is created. One-class kNN algorithms are created by computing a function of the $k$ smallest distances to the previous measurements. Performance is evaluated based on WiFi channel state information (CSI) measurements containing controlled changes in the channel as anomalies. When the feature vector space of legitimate data is close to convex, such as for average amplitudes of multiple CSI vectors, pointed and spherical one-class SVM reach the highest F1-score and balanced accuracy. For non-convex features such as individual CSI amplitude vectors, one-class kNN has the highest F1-score and balanced accuracy. Relatively high balanced accuracy values of one-class kNN with single normalised CSI vectors indicate the potential of this method for anomaly detection when single measurement or a low number of measurements need to be evaluated alone. Pointed one-class SVM and one-class kNN show the highest resilience towards imperfect parameter choices.
\end{abstract}

\maketitle

\section{Introduction}
\IEEEPARstart{R}{esilience} is a system property and describes that a system is able to bounce back into shape after undergoing pressure \cite{Meadows2008Thinking}. This means that resilient systems continue functioning even in the case of unanticipated events \cite{11591166}.  To achieve continuous functionality in technical systems, two options are possible: Either, mechanisms that detect unanticipated events can be implemented together with reactive adaptation mechanisms or continuous re-adaptation can be used. Under the former option, anomaly detection, i.e., the detection of rare events that deviate from legitimate operation, describes the first part of such resilience mechanisms. Given that anomalies are unanticipated and can be too rare to identify their statistical properties, one-class classification mechanisms become relevant. Within such, only one class of data is used to learn model parameters \cite{Khan_Madden_2014}. Remaining data not belonging to the class are considered anomalies. This means that an explicit modeling of a second class of data can be avoided with one-class mechanisms.

Where classification is required in real time, anomaly detection needs to process individual measurements as they arrive and, depending on the application, be implemented with low computational complexity \cite{11665774}. To design anomaly detection mechanisms themselves in a resilient form, drifts that occur within measurements must be handled. Furthermore, the usage of model assumptions needs to be minimized and avoided as much as possible as each assumption can deviate from reality \cite{11591166}. This motivates the need for anomaly detection algorithms that can evaluate measurements while they arrive when slow drifts in the legitimate data and computational complexity constraints exist.

Support vector machines (SVMs) and $k$ nearest neighbours (kNN) are established machine learning techniques that handle the cases of limited computational complexities. Most SVM and kNN algorithms, however, focus on the two-class case or multi-class case, where two or more classes of data are, often together with labels, present within the training data. For the one-class case, adaptations to these techniques exist. Thereby, instead of calculating support vectors to separate two classes, support vectors are calculated that encapsulate one class \cite{1260106,TAX19991191}. Instead of identifying the class to which most of the $k$ closest neighbours belong, the $k$ distances to the closest neighbours are evaluated \cite{10.1145/335191.335437}.

By using previous measurements recorded shortly before the classification of a feature vector as a reference instead of data from an early training phase, the problem of dynamic drifts can be addressed \cite{11665774}. This, however, requires to identify and neglect possible anomalies within the measurements used for reference. Moreover, this increases computational complexity in each iteration, making computational optimisation even more important. Four ideas are pursued in the following to create one-class SVM and kNN techniques for systems with the described requirements:
\begin{itemize}
    \item SVM techniques traditionally separate data into different classes based on linear hyperplanes, either in the original input space or in a higher-dimensional feature space induced by a kernel. As data from one class do not contain sufficient information in which direction from the data the hyperplane should be placed, the hyperplane can be placed in the direction of the new measurement, seen from the centre of the class available. The position of the hyperplane is then chosen based on the distribution of points within the class.
    \item Without utilising knowledge on the position of the new measurement, a spherical hyperplane can be used to separate legitimate data and anomaly data \cite{TAX19991191}. Centre and radius depend on the distribution of points within the class.
    \item The calculation of spherical hyperplanes can be accelerated by calculating centre and radius based on autoregressive filters. This avoids the usage of the full set of previous measurements during hyperplane computation.
    \item If the new measurement is not an anomaly, the distance to previous measurements will be low, while it is high for anomalies \cite{10.1145/335191.335437}. This property can be utilized in kNN techniques, which even allows the covering non-convex structures of legitimate data.
\end{itemize}

Multiple applications are relevant for dynamically adaptable one-class SVM and kNN algorithms. For example, they can be used to detect faults in a machine by evaluating sensor data \cite{Khan_Madden_2014}. Moreover, motion capturing systems can be implemented that detect motion in an environment where motion only occurs occasionally. In the field of information security, authentication methods, such as for physical layer authentication, aim to identify transmissions from illegitimate transmitters \cite{Roth2024}. Anti-tampering solutions use anomaly detection techniques to identify if devices are opened or manipulated physically \cite{9833631}. In this work, the algorithm performance will be demonstrated by detecting anomalies in wireless communication that are similar to anomalies in wireless motion capturing systems or anti-tamper radios.

\subsection{Related Works}
Various one class classification algorithms are reviewed and described in \cite{Khan_Madden_2014}, covering SVM, kNN, Bayesian and other methods. In \cite{11458548}, it has been suggested to transform two-class classification methods such as SVMs, neural networks or autoencoders into one-class methods by adding a second class with artificially generated data. SVMs require a hyperplane separating legitimate data and anomaly data. In \cite{1260106}, an one-class SVM is created by adding the origin as reference for anomalies. Points close to the origin are then treated as anomalies, while points further from the origin are seen as legitimate. In the least squares SVM algorithm from \cite{11458548}, the hyperplane is identified based on an artificial data set uniformly distributed over the data space. This leads to a hyperplane being chosen as a separation between dense measurement clusters and distant outliers of which a few occur within the training data. The work \cite{TAX19991191} calculates a sphere covering the data to separate the two classes. In \cite{10.1145/335191.335437}, one-class kNN algorithms are proposed aimed at finding a fixed number of outliers in a dataset. Thereby, the outliers are identified based on the maximum of the distances to the $k$ nearest neighbours. In \cite{Munroe2005}, the linear sum of the $k$ distances is used for classification instead of the distance of the furthest neighbour alone. From the perspective of applications in which data drifts occur, the core issue with the works \cite{Khan_Madden_2014,11458548,1260106,TAX19991191,10.1145/335191.335437,Munroe2005} is that they do not involve dynamic adaptation to react to data drifts. This is addressed in \cite{11665774}, where (outside of the context of SVM and kNN) dynamically adaptable anomaly detection schemes are implemented that contain moving average, autoregressive, and Kalman filters for dynamic feature prediction. In \cite{suk2025efficientvariantoneclasssvm}, an online-learning variant for one-class SVM has been derived that bases on the utilization of random Fourier features as kernel. Different to \cite{suk2025efficientvariantoneclasssvm}, in this work, no assumptions regarding kernels are made.

\subsection{Methodology}
Within this work, different one-class SVM and kNN algorithms are proposed that target to classify data as legitimate or anomaly in the presence of drifts. Thereby, the previous $N$ measurements are used as a reference to obtain dynamic adaptation. It is assumed that the $N$ reference values describe the legitimate data well. Anomaly data can be present up to a specified quantity, but no statistical information are assumed derivable. Within the SVM algorithms, the most likely non-anomaly data are removed to obtain the one-class case. Then, the first SVM algorithm aims to identify a hyperplane that separates the available reference data from anomalies in the direction of the new measurement. The second SVM algorithm aims to identify a spherical hyperplane around the available data class to separate legitimate and anomaly data. The kNN algorithm calculates a function of the $k$ distances to the new measurement's closest neighbours and a threshold value to classify measurements as legitimate and anomaly. For all three algorithms, classification is done via hypothesis tests. Within the design of the algorithms, classification quality and runtime are optimised.

The algorithms are implemented in an experimental setup based on two TP-Link N750 routers and the Atheros CSI tool for evaluation. Within the setup, different features are calculated from channel state information (CSI) that are used to detect anomalies in the channel. Anomalies are generated in a programmable way using a reconfigurable intelligent surface (RIS) such that statistical performance metrics as the F1-score can be computed. A measurement campaign is conducted where classification is done for multiple algorithms, parameter choices and features in real time. Algorithm performances are compared in terms of F1-score, balanced accuracy, algorithm resilience and computation time.

\subsection{Notation}
Scalars $a$, vectors $\bm{a}$, and sets $\mathcal{
A}$ are denoted in italic, boldface italic, and calligraphy letters respectively. $\|\bm{a}\|_2$ and $|\mathcal{A}|$ refer to $L_2$-norm and cardinally of set. $\mathrm{median}_{l=1,\dots,L}\bm{x}_l$ and $\mathrm{mean}_{l=1,\dots,L}\bm{x}_l$ are the element-wise median and mean over all elements of the vectors $\bm{x}_l$, respectively.

\section{Classification Algorithms}
Given is a sequence of input data vectors $\{\bm{x}_1,\dots,\bm{x}_N\}$, where each data vector $\bm{x}_n$ is of size $M\times 1$. At each timestamp $n$, the last $L<N$ measurements prior to input value $\bm{x}_n$ should be used to classify if $\bm{x}_n$ is an anomaly. The classification is binary, i.e., each measurement $\bm{x}_n$ should be classified as legitimate ($c_n=H_0$) or anomaly ($c_n=H_1$). Algorithms can also store data $\bm{d}_n$ from one computation to the next.
\begin{align}
    [c_n,\bm{d}_n] =f(\bm{x}_n|\bm{x}_{n-1},\dots,\bm{x}_{n-L},\bm{d}_{n-1}).
\end{align}
The restriction of $L$ measurements covers that a drift in the sequence of input data vectors can be present that would become relevant over longer sequences. In addition, limiting to $L$ measurements restricts computational complexity. 
Within the $L$ measurements, we assume that at maximum $A$ anomalies have occurred. It is further assumed that statistical properties of anomaly measurements cannot be reliably used to obtain information on future anomalies. For the SVM algorithms, it is assumed that the space of legitimate data is approximately convex and that anomalies occur only outside this convex space.

In each of the following subsections, a dynamically adaptive one-class classification algorithm is proposed that classifies data as legitimate or anomaly while utilizing the $L$ measurements recorded immediately before as reference. The first algorithm computes linear hyperplanes for separation that depend on the direction of the new measurement and is referred to as pointed one-class SVM. The second computes the narrowest spherical hyperplane that covers the data and is called spherical one-class SVM. As computing the smallest sphere covering the data requires multiple iteration steps, the spherical hyperplane is approximated in the third algorithm, referred to as autoregressive spherical one-class SVM, via autoregressive filters. The fourth algorithm used the distances to the $k$ nearest neighbours and is a one-class $k$ nearest neighbours algorithm. For pointed one-class SVM and one-class $k$ nearest neighbours, some equations offer flexibility in their design. Hence, different algorithm variants are described that distinguish only in individual equations.

\subsection{Pointed One-Class Support Vector Machine}\label{sec:DirSVM}
\begin{figure}
    \centering
    \input{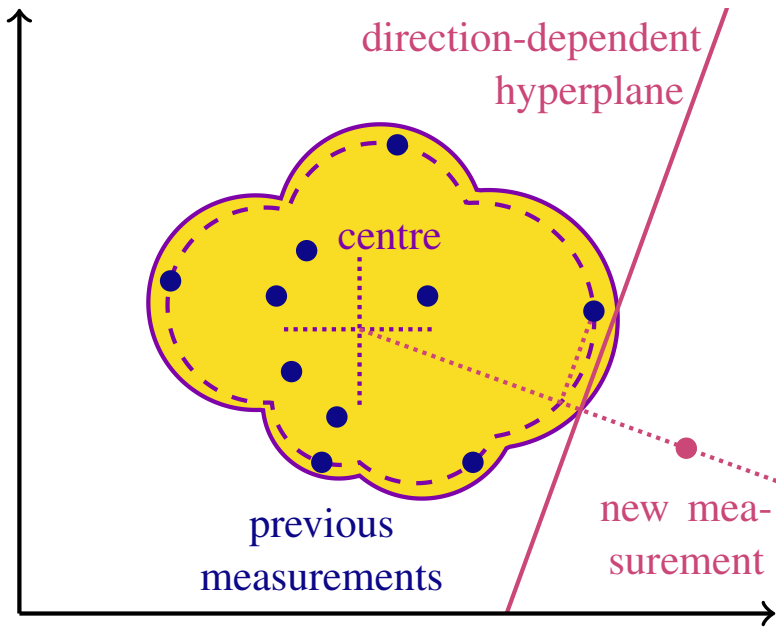}
    \caption{The pointed one-class SVM algorithm identifies the direction of the new measurement from the center of previous measurements. It then uses projections of previous measurements on the direction vector to determine a hyperplane to segregate legitimate and anomaly data. Hence, a new measurement within the yellow-shaded area is classified as legitimate, while a measurement outside the yellow-shaded area is classified as anomaly.}
    \label{fig:linear-svm-new}
\end{figure}

Linear SVM algorithms can only identify anomalies in one direction per hyperplane that is used for separation. As the direction of anomalies is not clear in the one-class case, the direction of the new measurement is used, seen from the centre of the previous recordings. Based on this, the $A$ most likely anomalies, i.e., the $A$ points furthest into the identified direction, are removed. After this, a hyperplane is found that has the lowest distance from the remaining measurements to potential outliers. The distance of the hyperplane from the centre is used to add a tolerance margin. The idea of the algorithm is illustrated in \figurename~\ref{fig:linear-svm-new}.

\subsubsection{Direction Identification}
The direction in which the new measurement $\bm{x}_n$ is located from the centre of the previous measurements $\bm{z}_n$ equals
\begin{align}
    \bm{g}_n&=\bm{x}_n-\bm{z}_n.
\end{align}
The centre can be defined in different algorithm variants as the median or mean of the previous $L$ measurements, i.e.,
\begin{align}
    \bm{z}_n&=\underset{l=1,\dots,L}{\mathrm{median}}\bm{x}_{n-l},\label{eq:new-median}\\
    \bm{z}_n&=\underset{l=1,\dots,L}{\mathrm{mean}}\bm{x}_{n-l}.\label{eq:new-mean}
\end{align}
If a low number of anomalies occurred in the previous measurements, the median is in theory less affected by these than the mean. The mean, however, is significantly faster to compute than the median. If computation time should further be reduced, the mean can be computed through an autoregressive filter \cite{11665774} in an alternative algorithm variant, i.e.,
\begin{align}
    \bm{z}_n&=F\bm{z}_{n-1}+(1-F)\bm{x}_{n-1},\label{eq:new-ARmean}\\
    \bm{z}_0&=0.
\end{align}

\subsubsection{Data Pre-Filtering}
To ensure that no or only a small amount of anomalies are within the data, we remove those data points that are most likely outliers. This means that we remove the $A$ vectors $\bm{x}_{n-l}$ whose projections on the direction $\bm{g}_n$ are maximal, which is equivalent to removing the $A$ vectors $\bm{x}_{n-l}$ with the highest
\begin{align}
    \bm{g}_{n}^T\bm{x}_{n-l}.\nonumber
\end{align}
For the remaining $B=L-A$ data, we use the notation $\bm{x}'_b$, $b=1,\dots,B$.

\subsubsection{Support Vector Calculation}
To calculate a hyperplane that separates data and anomalies, we calculate the closest hyperplane that separates the remaining $B$ data from their environment and then add a tolerance margin. To identify the closest hyperplane to the $B$ remaining points, the minimum value for $h_n$ is searched such that
\begin{align}
    \bm{g}_n^T\bm{x}_{b}'-h_n&\leq 0,&b=1,\dots,B.
\end{align}
This condition is fulfilled by the choice
\begin{align}
    h_n=\underset{b=1,\dots,B}{\max}\left(\bm{g}_n^T\bm{x}_b'\right).\label{eq:h}
\end{align}

Within data pre-filtering, $A$ out of $L$ measurements are removed, as these data might be anomalies. There is, however, no guarantee that an anomaly occurred within the $L$ measurements of interest. Hence, a tolerance margin is added proportionally to the distance of the hyperplane parameterised by $\bm{g}_n$ and $h_n$ and the centre $\bm{z}_n$. This means that the hyperplane used for classification is
\begin{align}
    \bm{g}_n^T\bm{x}-\alpha h_n+(\alpha-1) \bm{g}_n^T\bm{z}_n=0,
\end{align}
where $\alpha\geq 1$ is a factor determining the relative tolerance margin.

\subsubsection{Classification}
An incoming data measurement $\bm{x}_n$ is classified as
\begin{align}
    c_n=\begin{cases}
    H_0, & \bm{g}_n^T\bm{x}_n-\alpha h_n+(\alpha-1) \bm{g}_n^T\bm{z}_n\leq 0\\
    H_1, & \bm{g}_n^T\bm{x}_n-\alpha h_n+(\alpha-1) \bm{g}_n^T\bm{z}_n>0.
    \end{cases}
\end{align}
Thereby, $H_0$ means that the hypothesis is drawn that no anomaly is present, while $H_1$ stands for the hypothesis that an anomaly is present.

\subsection{Spherical One-Class Support Vector Machine}\label{sec:SpOCSVM}
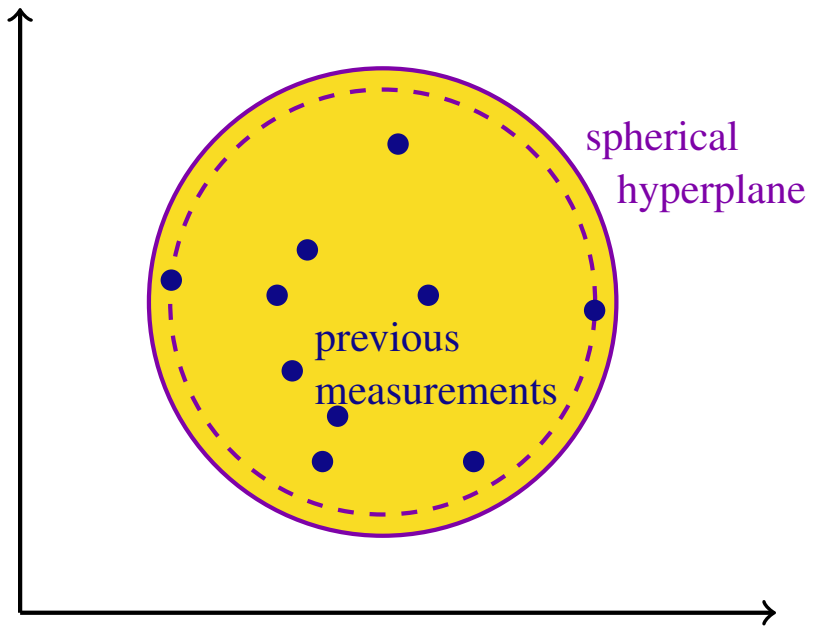
\begin{figure}
    \centering
    \definecolor{testcolor}{rgb}{0.977995,0.861432,0.142808}%
\definecolor{mycolor1}{rgb}{0.97223,0.58172,0.25408}%
\definecolor{mycolor2}{rgb}{0.79638,0.27798,0.47132}%
\definecolor{mycolor3}{rgb}{0.49343,0.01152,0.65803}%
\definecolor{mycolor4}{rgb}{0.05038,0.02980,0.52797}%
\begin{tikzpicture}

\draw[thick,mycolor3,fill=testcolor] (2.398,2.0552) circle(1.546cm);
\draw[thick,mycolor3,dashed] (2.398,2.0552) circle(1.4054cm);

    \draw[->,thick] (0,0)--(0,4);
    \draw[->,thick] (0,0)--(5,0);

    \node[circle,fill=mycolor4,inner sep=0.05cm] at (2,1) {};
    \node[circle,fill=mycolor4,inner sep=0.05cm] (B) at (2.1,1.3) {};
    \node[circle,fill=mycolor4,inner sep=0.05cm] at (1,2.2) {};
    \node[circle,fill=mycolor4,inner sep=0.05cm] (A) at (3.8,2) {};
    \node[circle,fill=mycolor4,inner sep=0.05cm] at (3,1) {};
    \node[circle,fill=mycolor4,inner sep=0.05cm] at (2.5,3.1) {};
    \node[circle,fill=mycolor4,inner sep=0.05cm] at (1.7,2.1) {};
    \node[circle,fill=mycolor4,inner sep=0.05cm] at (1.8,1.6) {};
    \node[circle,fill=mycolor4,inner sep=0.05cm] at (1.9,2.4) {};
    \node[circle,fill=mycolor4,inner sep=0.05cm] at (2.7,2.1) {};

    \node[text width=1.7cm,mycolor4,font={\baselineskip=10pt},xshift=-0.15cm] at ($(A)!0.5!(B)$) {\footnotesize previous measurements};
    \node[text width=1.7cm,mycolor3,font={\baselineskip=10pt},xshift=-0.15cm] at (4.95,2.95) {\footnotesize \hspace{-0.21cm}spherical hyperplane};
\end{tikzpicture}
    \caption{The spherical one-class SVM algorithms use one distance for all directions for classification. Previous measurements are used to calculate centre and radius of a spherical hyperplane. Hence, a new measurement within the yellow-shaded area is classified as legitimate, while a measurement outside the yellow-shaded area is classified as anomaly.}
    \label{fig:spherical-svm}
\end{figure}

A second approach is to parameterise a sphere that contains the legitimate data \cite{TAX19991191}. Such a sphere is defined as
\begin{align}
    \left\|\bm{x}-\bm{z}\right\|_2^2= r^2,\label{eq:sphere}
\end{align}
where $\bm{z}$ is the centre of the sphere and $r$ the radius. Points that lead to the left side of \eqref{eq:sphere} being smaller than or equal to $r^2$ are within the sphere and considered legitimate, while points that lead to the left side being greater than $r^2$ are outside the sphere and considered anomalies. The SVM algorithm applied after data pre-filtering is illustrated in \figurename~\ref{fig:spherical-svm}. Accordingly, the parameters $\bm{z}$ and $r$ are to be found to describe the smallest sphere covering the data. After this, a tolerance margin is added to take uncertainties into account. This gives us a sphere which can then be used for classification.  

\subsubsection{Data Pre-Filtering}
Before evaluating measurement $\bm{x}_n$, we remove the $A$ data that are most likely outliers. This means that we remove the $A$ values $\bm{x}_{n-l}$ that lead to the maximum
\begin{align}
    \left\|\bm{x}_{n-l}-\bm{z}_{n-1}\right\|_2^2.\nonumber
\end{align}
Within the first anomaly classification, we estimate $\bm{z}_{n-1}$ as the mean of all $\bm{x}_{n-l}$. A more accurate value of $\bm{z}_{n-1}$ is estimated during support vector calculation as discussed in the following paragraph. Hence, for later classifications, we use the value of $\bm{z}_{n-1}$ found optimal during the support vector calculation of the previous measurement. The remaining $B=N-A$ measurement values are referred to as $\bm{x}'_b$ in the following.

\subsubsection{Support Vector Calculation}

The smallest sphere covering all points $\bm{x}_b'$ is the one minimising the radius or squared, i.e.,
\begin{subequations}\label{eq:prob:sphere}
    \begin{align}
        \underset{\bm{z}_n,r_n}{\mathrm{minimise}}\quad& r_n^2\tag{\ref*{eq:prob:sphere}},\\
        \mathrm{subject\ to}\quad&\left\|\bm{x}_b'-\bm{z}_n\right\|_2^2\leq r_n^2,&b=1,\dots,B,\label{eq:distances}\\
        &r_n\geq 0.
    \end{align}
\end{subequations}
$r_n$ is lower-bounded by the left hand side of \eqref{eq:distances}. Hence, the optimal $\bm{z}_n$ can be found as the one minimising
\begin{align}
    p(\bm{z}_n)=\max_{b=1,\dots,B}\left\|\bm{x}_b'-\bm{z}_n\right\|_2^2.\nonumber
\end{align}
The derivative is
\begin{align}
    \frac{\partial p(\bm{z}_n)}{\partial \bm{z}_n}&=-2\left(\bm{x}_b'-\bm{z}_n\right),&b=\underset{b=1,\dots,B}{\mathrm{arg\ max}}\left\|\bm{x}_b'-\bm{z}_n\right\|_2^2.
\end{align}
This means that the $\bm{z}_n$ minimising $p(\bm{z}_n)$ can be found iteratively using a gradient method as
\begin{align}
    \bm{z}_n^{(j+1)}&=\bm{z}_n^{(j)}+\varepsilon\left(\bm{x}_{b^{(j)}}'-\bm{z}_n^{(j)}\right),\nonumber\\&\hspace{1.6cm}b^{(j)}=\underset{b=1,\dots,B}{\mathrm{arg\ max}}\left\|\bm{x}_b'-\bm{z}_n^{(j)}\right\|_2^2.\label{eq:g_iterative}
\end{align}
Thereby, $\varepsilon$ is a scaling factor for the step width. In different directions from the optimum, different gradients apply. Hence, the algorithm does not converge. Still, when tolerating an deviation of $\bm{z}_n$ in the range of $\varepsilon r_n$ from the optimum, a sufficiently good result is obtained after some iterations. Computational complexity can be limited by starting with the previously optimised $\bm{z}_{n-1}$ and setting a number of iterations $Q$ that fulfils a desired computational budget.

If a tolerance margin $\varepsilon^\star r_n$ should be reached after the last iteration with $\varepsilon=\varepsilon^\star$, this requires the estimate $\bm{z}_n$ to be off by a maximum of $2\varepsilon^\star r_n$ before the last iteration. This gives the idea of sequentially reducing $\varepsilon$ until $\varepsilon^\star$ to allow surpassing higher distances between the previously optimal $\bm{z}_{n-1}$ and the newly optimal $\bm{z}_{n}$ where needed. While halving $\varepsilon$ with every iteration is a theoretical upper-bound, smaller changes between consecutive $\varepsilon$ are needed as the distance of $\bm{x}_{b^{(j)}}'$ and $\bm{z}_n^{(j)}$ can be larger than the optimal $r_n$ at the beginning. Hence, a suitable choice for the last iteration is $\varepsilon=\varepsilon^\star$, for the second-last iteration $\varepsilon=1.5\varepsilon^\star$, for the third-last iteration $\varepsilon=1.5^2\varepsilon^\star$, etc. With this choice of $\varepsilon$ and $Q$ iterations, a maximum distance of $\sum_{q=0}^{Q-1}1.5^q\varepsilon^\star=2(1.5^Q-1)\varepsilon^\star$ can be surpassed between two consecutive classifications.

Once the optimal $\bm{z}_n$ is approximated, the optimal $r_n$ can be found from \eqref{eq:distances} as
\begin{align}
    r_n^2=\underset{b=1,\dots,B}{\mathrm{max}}\left(\left\|\bm{x}_b'-\bm{z}_n\right\|_2^2\right).\label{eq:r}
\end{align}

Starting from the $\bm{z}_{n-1}$ optimised during the previous classification, the $\bm{z}_n$ for the current classification can be found iteratively by solving $Q$ iterations of \eqref{eq:g_iterative} while decreasing $\varepsilon$ in each iteration. Then, the squared radius can be found as \eqref{eq:r}.

\subsubsection{Tolerance Margin}
The sphere found is the smallest within which the points $\bm{x}_b'$, $b=1,\dots,B$ fit. To add a tolerance margin, we multiply the radius by $\alpha$. This gives us an ellipsoid of
\begin{align}
    \left\|\bm{x}-\bm{z}_n\right\|_2^2&=r_n^2\alpha^2.
\end{align}
The variable $\alpha\geq1$ must be chosen such that the possibility is taken into account that parts of the data removed during pre-filtering might have been non-anomalous data.

\subsubsection{Classification}
The sphere with added tolerance margin can be used for classification of $\bm{x}_n$ as
\begin{align}
    c_n=\begin{cases}
        H_0,& \left\|\bm{x}_n-\bm{z}_n\right\|_2^2\leq r_n^2\alpha^2,\\
        H_1,& \left\|\bm{x}_n-\bm{z}_n\right\|_2^2>r_n^2\alpha^2.
    \end{cases}\label{eq:sphericalHypothesisTest}
\end{align}

\subsection{Autoregressive Spherical One-Class Support Vector Machine}\label{sec:ARSpOCSVM}
The calculation of the centre of the sphere in the above algorithm is computationally expensive. Hence, we provide an alternative spherical one-class SVM algorithm that calculates the centre of the sphere based on an autoregressive filter. Therefore, the centre of the sphere is dynamically adapted as \eqref{eq:new-ARmean}. The radius is dynamically adapted as
\begin{align}
    r_n^P=Fr_{n-1}^P+(1-F)\|\bm{x}_{n-1}-\bm{z}_{n-1}\|_2^P.\label{eq:AR_radius}
\end{align}
Within this expression, larger $P$ lead to more weight being put on the points at the edge of the circle, while smaller $P$ mean that the radius calculated is less affected by anomalies. Based on this, anomalies can be detected as \eqref{eq:sphericalHypothesisTest}. It should be noted that $r_n$ calculated via \eqref{eq:AR_radius} can differ from the actual radius of the data cluster. As $\alpha$ is multiplied with $r_n$ in \eqref{eq:sphericalHypothesisTest}, an estimation bias of $r_n$ can be compensated by adjusting $\alpha$ accordingly. 

\subsection{\texorpdfstring{One-Class $k$-Nearest Neighbours}{One-Class k-Nearest Neighbours}}\label{sec:KNN}
\begin{figure}
    \centering
    \input{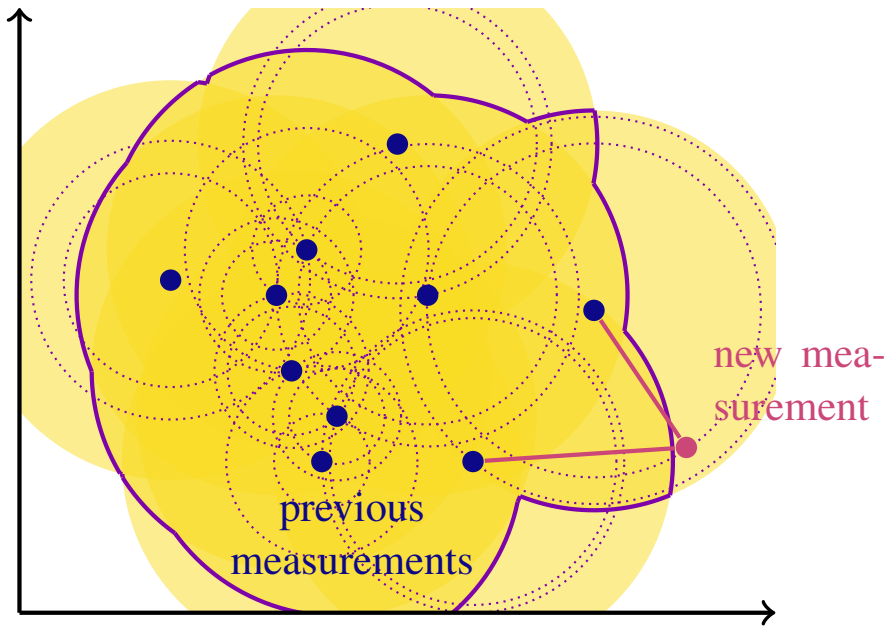}
    \caption{The one-class kNN algorithm measures for each new measurement distances to $k$ (in the illustration $k=2$) neighbours and calculates a function (such as the maximum) of the distances. It then compares the function value to function values obtained for previous measurements. This way, new points within the solid purple line are classified as legitimate, while points outside the solid purple line are classified as anomaly.}
    \label{fig:knn}
\end{figure}
The one-class kNN algorithm finds for each new measurement the $k$ nearest neighbours and calculates a function (discussed below) of the $k$ distances for classification. In the illustration in \figurename~\ref{fig:knn}, the function used to determine legitimacy is the maximum of the distances of the $k=2$ closest neighbours. If the function value is below a threshold value calculated from values of the function obtained for previous measurements, the measurement is classified as legitimate, while otherwise it is considered an anomaly. To limit computational complexity, the function of distances is calculated for each point only once when the measurement is arriving. For follow up measurements, the previously calculated values serve as reference. 

\subsubsection{Distance Calculation}

The distance between $\bm{x}_{n-l}$ and the new measurement $\bm{x}_n$ can be obtained via any norm or weighted norm such as the $L_2$-norm
\begin{align}
    d_{n,n-l}=\left\|\bm{x}_n-\bm{x}_{n-l}\right\|_2.
\end{align}
The distances of the $k$ nearest neighbours can be found as
\begin{align}
    \mathcal{D}_n&=\big\{d_{n,n-l}\leq d_{n,\max}\mathrm{\ with\ }d_{n,\max}\nonumber\\&\hspace{2cm}\mathrm{\ such\ that\ }|\{d_{n,n-l}\leq d_{n,\max}\}|=k\big\}.
\end{align}
The $k$ distances are then, depending on the algorithm variant, fed into a function that equals the sum of the distances within $\mathcal{D}_n$ in logarithmic, linear \cite{Munroe2005} or quadratic form or the maximum \cite{10.1145/335191.335437}, i.e.,
\begin{align}
    s_n&=\sum_{d\in\mathcal{D}_n}\log(1+d),\label{eq:logsum}\\
    s_n&=\sum_{d\in\mathcal{D}_n} d,\label{eq:linsum}\\
    s_n&=\sum_{d\in\mathcal{D}_n}d^2,\label{eq:quadsum}\\
    s_n&=\max\left(d\in\mathcal{D}_n\right).\label{eq:max}
\end{align}
The four equations vary in the relative weight given to the different distances. While \eqref{eq:logsum} gives a comparably high weight to the lowest of the $k$ distances, \eqref{eq:max} gives all weight to the largest distance in $\mathcal{D}_n$.

\subsubsection{Threshold Calculation}
To calculate a threshold $\eta_n$ that specifies a boundary between values of $s_n$ classified as legitimate and anomaly, the previous values $\{s_{n-1},\dots, s_{n-L}\}$ are used as reference. Out of these, first the $A$ largest function values $s_{n-l}$ are removed as they could be potential anomalies. The remaining distances are referred to as $s'_{b}$, $b=1,\dots,B$. Out of these values, the peak and median value can be used to determine the threshold value. For this, different algorithm variants can be formulated as
\begin{align}
    \eta_n&=\alpha\underset{b=1,\dots,B}{\max}\left(s'_b\right)-(\alpha-1)\underset{b=1,\dots,B}{\mathrm{mean}}\left(s'_b\right).\label{eq:mean}\\
    \eta_n&=\alpha\underset{b=1,\dots,B}{\max}\left(s'_b\right)-(\alpha-1)\underset{b=1,\dots,B}{\mathrm{median}}\left(s'_b\right),\label{eq:median}
\end{align}

\subsubsection{Classification}
Based on $s_n$ and $\eta_n$, a classification of a new measurement is obtained as
\begin{align}
    c_n=\begin{cases}
        H_0,& s_n\leq \eta_n,\\
        H_1,& s_n> \eta_n.
    \end{cases}
\end{align}

\section{Performance Evaluation}
\begin{figure}
    \centering
    \begin{tikzpicture}
\node[draw,thick,circle,text width=1.0cm,align=center,minimum height=1.4cm,font={\baselineskip=10pt}] (A) at (0,0) {\footnotesize no anomaly};
\node[draw,thick,circle,text width=1.0cm,align=center,minimum height=1.4cm,font={\baselineskip=10pt}] (B) at (3,0) {\footnotesize anomaly};
\draw[thick,->] (A) to[out=-145,in=-90](-1.3,0)node[left]{\footnotesize 0.985}to[out=90,in=145](A);
\draw[thick,->] (A) to[out=35,in=145]node[above,midway]{\footnotesize 0.015}(B);
\draw[thick,->] (B) to[out=-145,in=-35]node[below,midway]{\footnotesize 0.2}(A);
\draw[thick,->] (B) to[out=35,in=90](4.3,0)node[right]{\footnotesize 0.8}to[out=-90,in=-35](B);
\end{tikzpicture}
    \caption{Markov chain of anomalies within the measurement setup.}
    \label{fig:markov-anomaly}
\end{figure}
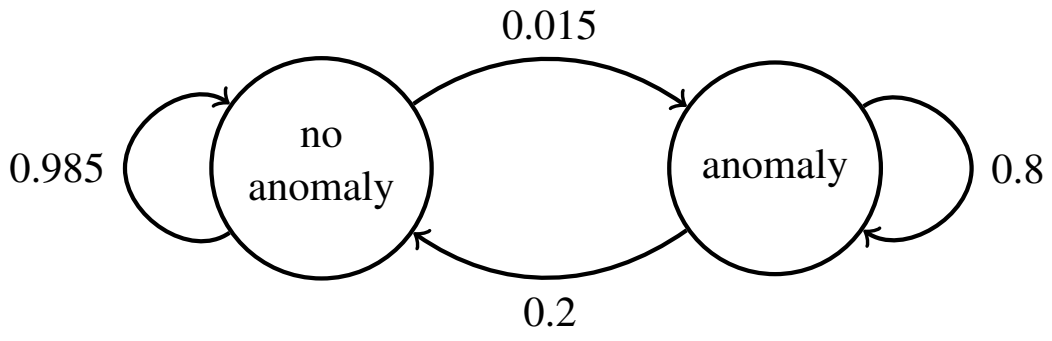

Within an office room at our university, two TP-Link N750 wireless routers running the Atheros CSI tool are used to detect anomalies. One router continuously injects packets into the radio environment, while the other router receives packets, measures the wireless channel and forwards the channel measurements to a PC. At the PC, a Matlab program bundles measurements and extracts a few features, which are independently evaluated with the above algorithms in real time. Each channel measurement consists of data for each pair of three transmit and three receive antennas and for $56$ subcarriers in the \SI{5}{GHz} band, so that each measurement vector has $504$ entries. Within the setup, a reconfigurable intelligent surface (RIS) \cite{10389095} is used to inject anomalies that are comparable to anomalies that occur due to human movement in a motion tracking system \cite{Staat2021IRShieldAC}. When no anomaly is supposed to be present, the RIS is off, while when an anomaly is supposed to be present, the RIS is fluctuating randomly. The setup matches in wide parts the setup from the performance benchmarks section of \cite{11665774}. The RIS changes between measurements used for consecutive classifications between generating anomalies and not generating anomalies as shown in \figurename~\ref{fig:markov-anomaly}. With the parameters indicated in \figurename~\ref{fig:markov-anomaly}, a portion of $0.07$ of the time anomalies are present, while a portion of $0.93$, no anomalies are present.
Channel measurements from \SI{0.2}{s} are used to calculate the following features:
\begin{itemize}
    \item The element-wise standard deviation of all amplitude vectors of CSI measurements from within \SI{0.2}{s}.
    \item The element-wise standard deviation of all normalised amplitude vectors of CSI measurements from within \SI{0.2}{s}.
    \item The time-average of all amplitude vectors of CSI measurements from within \SI{0.2}{s}.
    \item The time-average of all normalised amplitude vectors of CSI measurements from within \SI{0.2}{s}.
    \item A single amplitude vector of a CSI measurement.
    \item A single normalised amplitude vector of a CSI measurement.
\end{itemize}
The first four features are chosen because of their good performance with algorithms based on moving average and autoregressive filters in \cite{11665774}. The last two features are chosen as each of these feature vectors only depends on a single CSI measurement, which reduces the effort to generate a feature vector significantly. Within the algorithms, evaluation is done based on $L=200$ feature vectors and an assumed maximum number of anomalies $A=30$, which equals a share of $0.15$ of the feature vectors. Within the time interval used for evaluation, legitimate data of features involving element-wise standard deviation or time-averaging are close to convex, while legitimate data of features that only depend on a single CSI measurement are non-convex.  Autoregressive formulas contain the parameter $F=\frac{1}{L}=0.005$. For the one-class kNN algorithm and the first four features, $k=20$ is chosen, while for the last two features, $k=2$ is selected. The values of $k$ are chosen heuristically due to their good performance in initial measurements.

\begin{figure*}
    \centering
    \scalebox{0.97}{\input{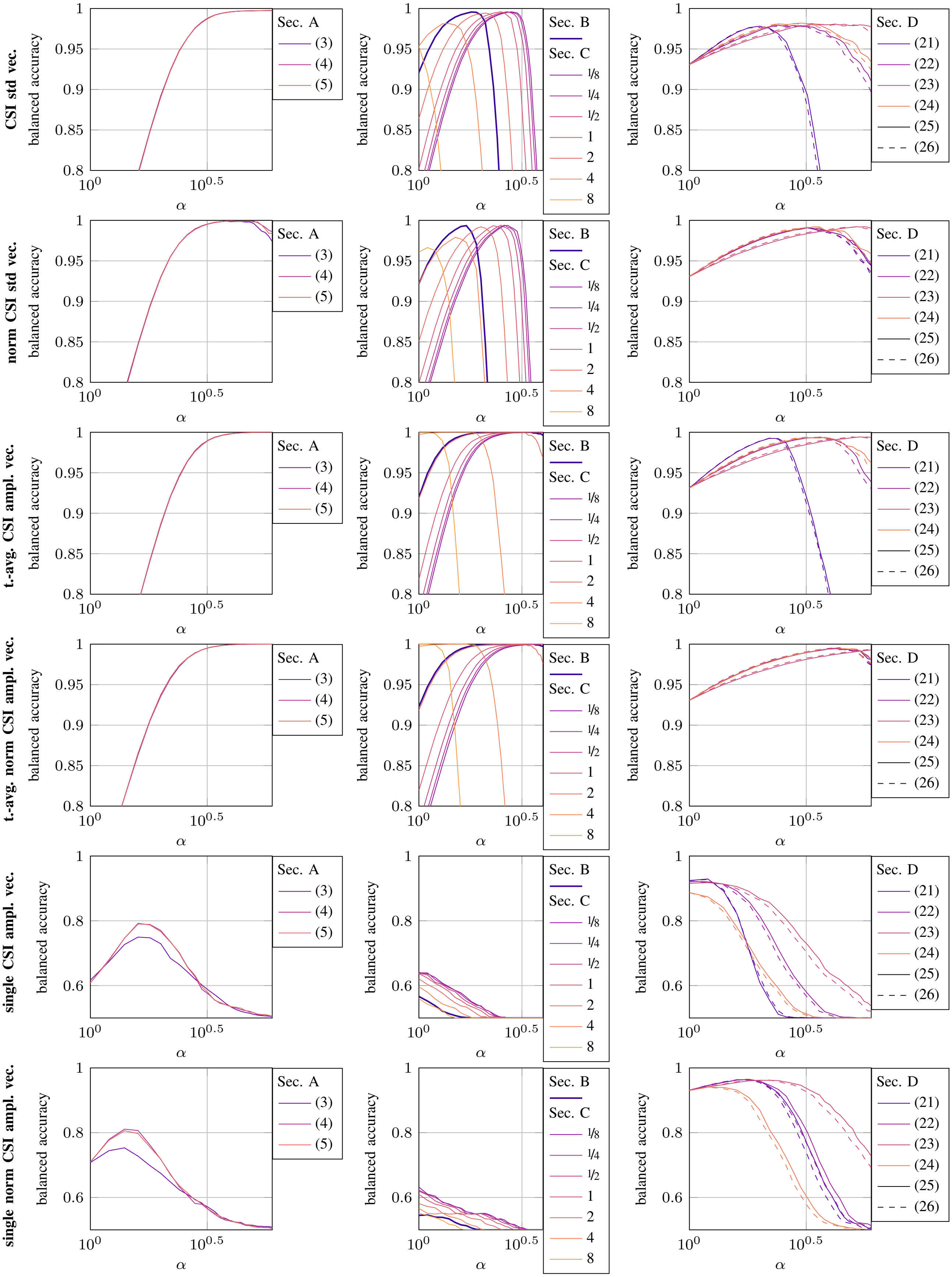}}\vspace{-4.40862pt}
    \caption{Balanced accuracy over $\alpha$ for different algorithms and features.}
    \label{fig:data_alpha}
\end{figure*}

\begin{figure*}
    \centering
    \scalebox{0.97}{\input{figures/2026-10-12-F1}}\vspace{-4.40862pt}
    \caption{Balanced accuracy over $\alpha$ for different algorithms and features.}
    \label{fig:data_F1_alpha}
\end{figure*}
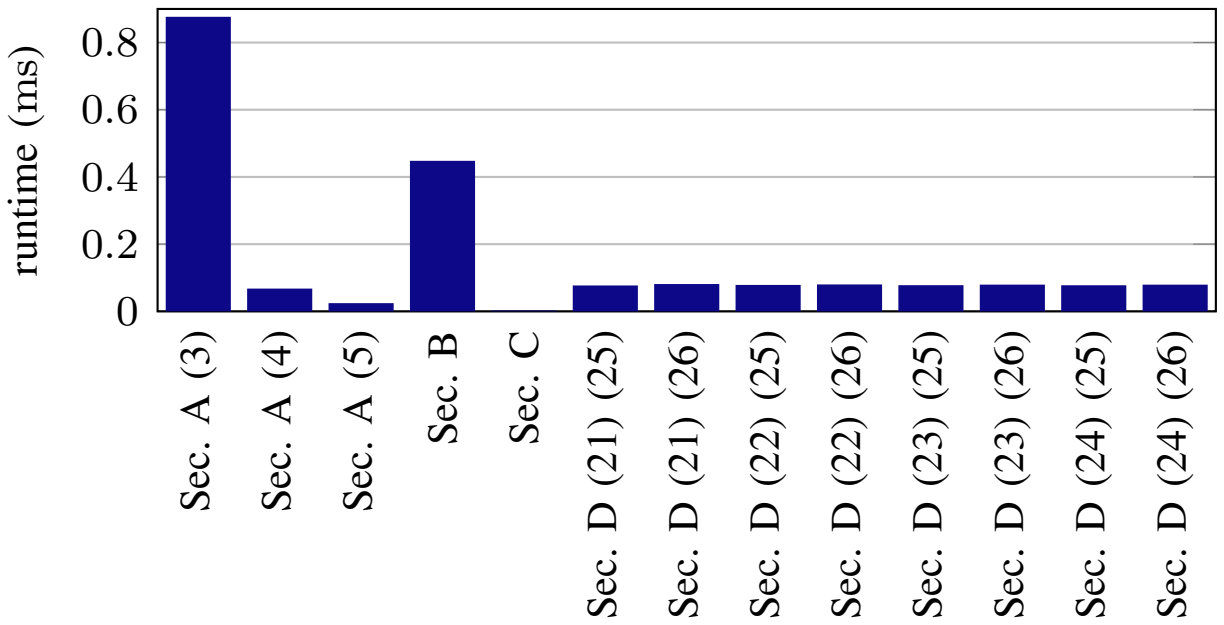
\begin{figure}
    \centering
    \begin{NoHyper}
%
%
\definecolor{mycolor1}{rgb}{0.05038,0.02980,0.52797}%
\begin{tikzpicture}

\begin{axis}[%
width=7cm,
height=2cm,
at={(0.758in,0.481in)},
scale only axis,
bar shift auto,
xmin=0.5,
xmax=13.5,
xtick={ 1,  2,  3,  4,  5,  6,  7,  8,  9, 10, 11, 12, 13},
    xtick style={draw=none},
    xticklabels={Sec.~\ref{sec:DirSVM} {\eqref{eq:new-median}}, {Sec.~\ref{sec:DirSVM} \eqref{eq:new-mean}}, {Sec.~\ref{sec:DirSVM} \eqref{eq:new-ARmean}}, {Sec.~\ref{sec:SpOCSVM}}, {Sec.~\ref{sec:ARSpOCSVM}}, {Sec.~\ref{sec:KNN} \eqref{eq:logsum} \eqref{eq:mean}}, {Sec.~\ref{sec:KNN} \eqref{eq:logsum} \eqref{eq:median}}, {Sec.~\ref{sec:KNN} \eqref{eq:linsum} \eqref{eq:mean}}, {Sec.~\ref{sec:KNN} \eqref{eq:linsum} \eqref{eq:median}}, {Sec.~\ref{sec:KNN} \eqref{eq:quadsum} \eqref{eq:mean}}, {Sec.~\ref{sec:KNN} \eqref{eq:quadsum} \eqref{eq:median}}, {Sec.~\ref{sec:KNN} \eqref{eq:max} \eqref{eq:mean}}, {Sec.~\ref{sec:KNN} \eqref{eq:max} \eqref{eq:median}}},
    xticklabel style={rotate=90},
ymin=0,
ymax=0.9,
ylabel={runtime (\si{ms})},
axis background/.style={fill=white},
font=\footnotesize,
ymajorgrids
]
\addplot[ybar, bar width=0.8, fill=mycolor1,draw=none] table[row sep=crcr] {%
1	0.876643128290598\\
2	0.0677212057051282\\
3	0.0243793440811966\\
4	0.447991959247312\\
5	0.00240124211725551\\
6	0.0770175563461538\\
7	0.0812859438888889\\
8	0.0786125695726496\\
9	0.0800558587820513\\
10	0.0778461321153846\\
11	0.0795056058119658\\
12	0.077645183482906\\
13	0.0794230907051282\\
};

\end{axis}
\end{tikzpicture}%
\end{NoHyper}
    \caption{Runtime of an average iteration of the algorithm, averaged over all features and parameters shown}
    \label{fig:runtime}
\end{figure}

The setup is run over multiple hours during times when the office room in which the routers are placed and the neighbouring office rooms are not in use. Features from \num{30000} time instants are evaluated which are measured after the algorithm has run enough times for all parameters to converge. The algorithm results of all algorithm variants and multiple parameter choices are generated in real-time based on the same data. For pointed one-class SVM, the variants specified in equations \eqref{eq:new-median}, \eqref{eq:new-mean} and \eqref{eq:new-ARmean} are run with parameter choices $\alpha\in\{1,1.2,1.4,\dots,6\}$. For spherical one-class SVM and autoregressive spherical one-class SVM, the setup is run with $\alpha\in\{1,1.1,1.2\dots,4\}$. The autoregressive option is run with $P\in\{\nicefrac{1}{8},\nicefrac{1}{4},\nicefrac{1}{2},1,2,4,8\}$. The one-class kNN algorithm is run for each of the variants \eqref{eq:logsum}, \eqref{eq:linsum}, \eqref{eq:quadsum} and \eqref{eq:max}, combined with either of \eqref{eq:mean} and \eqref{eq:median} and $\alpha\in\{1,1.2,1.4,\dots,6\}$. For each feature and algorithm variant, the achieved balanced accuracy and F1-score are shown over $\alpha$ in \figurename~\ref{fig:data_alpha} and \figurename~\ref{fig:data_F1_alpha}, respectively. Balanced accuracy is an accuracy metric that involves weights such that classifications of data belonging to both classes have equal impacts. Hence, this metric is, different to F1-score, independent of the distribution of input data. Balanced accuracy is equal to the average of recall and specificity, while F1-score is the harmonic mean of precision and recall. 

Within the plots, the value of the peak of each curve indicates the highest balanced accuracy or F1-score that can be obtained with the algorithm and feature shown. When focusing on the first four features, it can be observed that most algorithm variants achieve balanced accuracy values of significantly more than \num{0.95} and that the peaks of balanced accuracy and F1-scores of most algorithm variants occur with similar values of $\alpha$. The algorithms achieving the highest F1-score and balanced accuracy vary among the first four features between pointed and spherical SVM, which explicitly take into account that legitimate data are close to convex.

When a single CSI amplitude vector or a single normalised CSI amplitude vector are used as features, the proposed algorithms perform significantly different compared to the other features. For these features, one-class kNN achieves significantly larger balanced accuracy and F1-score than pointed one-class SVM, which again achieves significantly higher balanced accuracy than the spherical algorithms. This shows that the algorithm design has a significantly larger impact on these metrics than the choice of individual equations. The choice of individual equations still has an impact. For example, the logarithmic sum and linear sum variants of one-class kNN significantly outperform the maximum variant for the last two features. For single CSI amplitude vector and single normalised CSI amplitude vector, parameter choices maximising F1-score and parameter choices maximising balanced accuracy diverge, showing that an optimal parameter choice depends on the design objective. The relatively high balanced accuracy of the kNN algorithms indicates that these algorithms have the potential of implementing channel-based anomaly detection mechanisms with a single channel measurements (or a very low number of channel measurements) and without the need of averaging over larger amounts of data. This makes one-class kNN algorithms interesting for applications in which channel measurements are costly or available in only low quantities.

While the largest peak shows the maximum achievable balanced accuracy and F1-score, the width of the peaks indicates algorithm resilience. All curves in \figurename~\ref{fig:data_alpha} and \figurename~\ref{fig:data_F1_alpha} are shown with a logarithmic horizontal axis and scaled such that a change of $\alpha$ by the same percentage has an equal-distance representation in all plots. For CSI standard deviation vector and normalised CSI standard deviation vector, the widest peaks (aka highest resilience) is observed within the pointed SVM algorithms and some of the one-class kNN variants. For time-averaged CSI amplitude vectors and normalised CSI amplitude vectors, variants of all algorithms exist that have wide peak. For the single CSI amplitude vector and single normalised CSI amplitude vector, the widest peaks are obtained by one-class kNN algorithms, especially in the variants involving quadratic sum \eqref{eq:quadsum}.

Further insights into the resilience can be obtained by comparing the performance across features for identical values of $\alpha$ leading to high balanced accuracy and F1-score. Where the optimal parameters vary across features, this indicates that a parameter choice is more likely to become sub-optimal when data change. Meanwhile, similar parameter choices for all features indicate high resilience towards drifts in the data. When first focusing on the first four features, various algorithms either have peaks in proximity to each other or points can be identified that lead to high balanced accuracy or F1-scores across plots. However, for the last two features, significantly different peaks occur, indicating that for all algorithms parameter choices need to be to at least some extent data-dependent. Recall that the values of $k$ chosen in the kNN algorithms are different for the first four and the last two features, indicating that more than one parameter might be chosen in a data-dependent way. A comparison of the behaviour of the curves to the left and the right of the peaks, i.e., $\alpha$ chosen slightly too small and slightly too large, shows that a steeper decline of balanced accuracy and F1-score is observed for $\alpha$ being larger than the optimal value. Given that uncertainty in the data statistics can shift the position of the peaks, it could be a strategy to chose $\alpha$ slightly smaller than optimal to avoid $\alpha$ being too large.

The average runtime of one iteration of the different algorithms in our setup is shown in \figurename~\ref{fig:runtime}. The fastest of all algorithms is the autoregressive spherical one-class SVM algorithm of Sec.~\ref{sec:ARSpOCSVM}, which needs in our experiments only around 10\% of the time of the second-fastest algorithm. The pointed SVM algorithms show that the choice of individual mathematical operations can have a significant impact on the runtime. Especially, the element-wise median function \eqref{eq:new-median} slows down the pointed SVM algorithm significantly. Changing from the median to the faster mean \eqref{eq:new-mean} or even autoregressive mean \eqref{eq:new-ARmean} significantly speeds up the algorithm. The kNN algorithm runs comparable fast in all algorithm variants, even though it is slower than pointed SVM with mean and autoregressive mean. The difference between scalar median \eqref{eq:median} and scalar mean \eqref{eq:mean} has only a small impact on the runtime that is barely visible in the plots. The spherical one-class SVM algorithm of Sec.~\ref{sec:SpOCSVM} has a larger runtime than all other algorithms except the pointed SVM variant involving element-wise median computing \eqref{eq:new-median}. While one-class kNN is slower than some of the other algorithms, this algorithm is capable of handling non-convex features like single normalised CSI amplitude vectors that can be less costly to generate than features requiring multiple CSI measurements.

\section{Discussion}

\subsection{Runtime and Storage Requirements}

All of the algorithm variants investigated in this work need less than one millisecond per classification in our setup, most of the algorithm variants even less than $0.1$ milliseconds. The average runtime of the proposed algorithms can further be enhanced by using the same reference values for multiple classification events instead of re-calculating the parameters for each new measurement to be evaluated. Such a modification would have the highest impact on the spherical SVM algorithm from Sec.~\ref{sec:SpOCSVM}, as a large share of the runtime of this algorithm is used to re-optimise $\bm{z}_n$ and $r_n$, and only a small share of the mathematical operations depends on the feature vector $\bm{x}_n$. In comparison to kNN algorithms for static data that depend on the storage of large sets of data to which distances are calculated \cite{Khan_Madden_2014}, the kNN algorithm from Sec.~\ref{sec:KNN} reduces storage requirements by only requiring the last $L$ measurements as reference for the new measurement at point $n$. Meanwhile, storage requirements for the SVM algorithms from Sec.~\ref{sec:DirSVM} and Sec.~\ref{sec:SpOCSVM} are larger than the ones of static SVM algorithms, as in addition to optimal support vectors, reference data of the last classifications must be stored.

\subsection{Stability and Algorithm Resilience}
If measurements change abruptly, the proposed algorithms can reach a state where reference values significantly deviate from measurements. After a while, however, the algorithms converge back to a state of normal operation as reference values become updated and autoregressive variables converge to the new state. Even in the hypothetical case that a variable reaches NaN or $\infty$, reference data sets become updated quickly. A state that contains values of NaN or $\infty$ can only be stable if autoregressive variables \eqref{eq:new-ARmean} and \eqref{eq:AR_radius} used in parts of the SVM algorithms contain NaN or $\infty$. Given that the measurement values evaluated above only contain finite values, the variables \eqref{eq:new-ARmean} and \eqref{eq:AR_radius} did not reach NaN or $\infty$ within our experiments. This discussion indicates for the case that all values remain finite that algorithms that only depend on reference values converge faster back to the state of normal operation than algorithms including autoregressive variables. All of the proposed algorithms only include implicit model assumptions regarding convexity, deviation of anomaly data from legitimate data, and the speed at which the distribution can change. Avoiding more detailed model assumptions contributes to resilience towards changes in the data. Still, the optimal parameter choice of all algorithms depends on the properties of the features being evaluated, which indicates the presence of limits for adaptability of parameter choices.

\subsection{Recommendations for Future Research}
The above analysis shows that optimal parameter choices within all algorithms depend on the data being evaluated. For future research, it could be interesting to develop methods that adapt parameter choices automatically depending on the input data. Also, one-class algorithms and multi-class algorithms could be combined into unsupervised multi-class algorithms.

Moreover, the algorithms discussed in this work can be analysed in the context of applications, such as in the context of motion detection, security, or fault detection. Additionally, application-specific optimisations of the algorithms can be interesting. For example, when anomalies occur in multiple sequential feature vectors, two threshold values can be used. Out of these, the larger could trigger a detection immediately, while the lower threshold value could only trigger an anomaly when surpassed twice at sequential time instants.

\section{Conclusion}
In this paper, different one-class SVM and kNN algorithms have been proposed that are dynamically adaptable and lightweight. Different algorithms can be preferred depending on if in an application statistical metrics, resilience, or runtime are considered most important. Pointed and spherical one-class SVM algorithms reach the highest values of balanced accuracy and F1-score for features that are close to convex, while one-class kNN reaches the highest balanced accuracy for non-convex features. One-class kNN even achieves a high balanced accuracy for anomaly detection based on single CSI vectors that do not involve aggregating information from multiple measurements. Pointed one-class SVM algorithm shows wide peaks for all convex features, and for all algorithms variants parameter choices exist with high balanced accruacy and F1-score accross convex features, indicating that resilient parameter choices are possible. Still, differences in the location of peaks for features that are close to convex and non-convex with the same algorithms show limits in using the same parameters for different data.

\bibliographystyle{IEEEtran}
\bibliography{main}

\end{document}